\pdfoutput=1
\documentclass[letterpaper,twocolumn,10pt]{article}
\usepackage{usenix2019_v3}

\usepackage{xcolor}
\usepackage{xspace}
\usepackage{needspace}
\usepackage{mathtools}
\usepackage{amssymb}
\usepackage{bm}
\usepackage{enumitem}
\usepackage{textcomp}

\usepackage{graphicx}
\usepackage{subcaption}
\usepackage{tikz}
\usepackage[font=small,labelfont=bf,skip=4pt]{caption}
\usepackage{tabularx}
\usepackage{multirow}
\usepackage{booktabs}
\usepackage{makecell}
\usepackage[figuresleft]{rotating}
\usepackage[flushleft]{threeparttable}
\usepackage{colortbl}

\usepackage{algorithmicx}
\usepackage{algorithm}
\usepackage[noend]{algpseudocode}

\algnewcommand\algorithmicinput{\textbf{Input:}}
\algnewcommand\Input{\item[\algorithmicinput]}
\algnewcommand\algorithmicoutput{\textbf{Output:}}
\algnewcommand\Output{\item[\algorithmicoutput]}

\usepackage[utf8]{inputenc}
\usepackage[most]{tcolorbox}
\usepackage{soul}
\usepackage{siunitx}
\usepackage[scaled=0.90]{inconsolata}
\usepackage{pifont}
\usepackage{xurl}
\usepackage{cleveref}
\usepackage{marginnote}

\makeatletter
\providecommand{\titletopskip}{-1.15em}
\providecommand{\titleauthorskip}{1.10em}
\providecommand{\authorbodyskip}{1.75em}
\def\@maketitle{%
  \newpage
  \null
  \vskip \titletopskip
  \begin{center}%
    {\fontsize{12.8}{15.4}\selectfont\bfseries \@title \par}%
    \vskip \titleauthorskip
    {\large\itshape
      \lineskip .4em
      \begin{tabular}[t]{c}\@author\end{tabular}\par}%
  \end{center}%
  \par
  \vskip \authorbodyskip
}
\def\abstract{%
  \begin{center}%
    {\large\bfseries \abstractname\vspace{-0.45em}\vspace{\z@}}%
  \end{center}%
}

\makeatother

\usepackage[noindentafter]{titlesec}
\titleformat{\section}{\normalfont\large\bfseries}{\thesection}{0.8em}{}
\titleformat{\subsection}{\normalfont\fontsize{10.5}{12.5}\selectfont\bfseries}{\thesubsection}{0.7em}{}
\titleformat{\subsubsection}{\normalfont\normalsize\bfseries}{\thesubsubsection}{0.6em}{}
\titleformat{\paragraph}[runin]{\normalfont\normalsize\bfseries}{\theparagraph}{0pt}{\frenchspacing}
\titlespacing*{\section}{0pt}{8.0pt plus 1.8pt minus 1.5pt}{4.2pt plus 0.8pt minus 0.5pt}
\titlespacing*{\subsection}{0pt}{6.4pt plus 1.5pt minus 1.0pt}{3.2pt plus 0.6pt minus 0.5pt}
\titlespacing*{\subsubsection}{0pt}{5.0pt plus 1.0pt minus 0.8pt}{2.5pt plus 0.5pt}
\titlespacing*{\paragraph}{0pt}{1.0pt plus 0.5pt minus 0.3pt}{0.4em plus 0.12em minus 0.08em}

\hypersetup{linkcolor=black}
\usepackage{balance}

\graphicspath{{figures/}{figures/e2e-suite-preview/}}

\newcommand{\sys}{Eidolon\xspace}
\newcommand{\spec}{DraftCore\xspace}
\newcommand{\mirror}{MirrorDesk\xspace}
\begin{document}

\date{}

\title{Eidolon: Accelerating OS Agent Serving with Speculative Action Execution}

\author{%
  \normalfont\fontsize{10.5}{13}\selectfont
  Zerui Wang\textsuperscript{1,3}\quad
  Qinghao Hu\textsuperscript{2}\quad
  Hanjing Wang\textsuperscript{3}\quad
  Haojie Duanmu\textsuperscript{1,3}\quad
  Haoran Xu\textsuperscript{1,3} \\[2pt]
  \normalfont\fontsize{10.5}{13}\selectfont
  Jihu Guo\textsuperscript{3,4}\quad
  Xingcheng Zhang\textsuperscript{3}\quad
  Dahua Lin\textsuperscript{3,5}\quad
  Peng Sun\textsuperscript{6}\quad
  Rong Chen\textsuperscript{1} \\[6pt]
  \normalfont\fontsize{9.5}{12}\selectfont\itshape
  \textsuperscript{1}Shanghai Jiao Tong University\quad
  \textsuperscript{2}MIT\quad
  \textsuperscript{3}Shanghai Artificial Intelligence Laboratory \\[1pt]
  \normalfont\fontsize{9.5}{12}\selectfont\itshape
  \textsuperscript{4}Fudan University\quad
  \textsuperscript{5}The Chinese University of Hong Kong\quad
  \textsuperscript{6}Unaffiliated
}

\maketitle

\begin{abstract}

OS agents, also known as computer-use agents, drive desktop applications through a sequential loop that waits for desktop execution at each step.
Existing optimizations accelerate model inference or interleave concurrent tasks, improving throughput without reducing desktop execution time.
Our key insight is that although thinking tokens dominate policy generation, the next GUI action can often be determined by the current screenshot and history before thinking completes.\looseness=-1

Based on this insight, we present \sys, an OS agent serving system that hides desktop execution latency by overlapping \emph{speculative action execution} with ongoing policy thinking.
\sys co-designs two components.
First, \spec piggybacks activated-LoRA drafters onto the policy's frozen weights and prefix KV cache to generate candidate actions early with minimal decoding overhead.
Second, \mirror introduces a new OS primitive, \texttt{dfork} (desktop fork), to isolate speculative execution until policy verification by directly reusing the shared guest kernel and duplicating only desktop processes and their associated state via copy-on-write.
Evaluations on OSWorld show that \sys speeds up step execution by up to 1.44$\times$, reaching 89--93\% of the zero-overhead overlap bound without compromising task success.
Moreover, \mirror forks desktops within 62\,ms, 8.8--48.2$\times$ faster than existing sandbox cloning.\looseness=-1

\end{abstract}

\section{Introduction}
\label{sec:intro}

OS agents, also known as computer-use agents, use vision-language models (VLMs) to automate desktop software by interpreting screenshots and issuing actions through graphical user interfaces (GUIs)~\cite{xie2024osworld,wang2025opencua,qin2025uitars,anthropic2024computeruse}.
This visual interface enables diverse tasks, including editing documents, managing spreadsheets, and moving data across apps~\cite{anthropic2024computeruse,openai2025cua}.
Advances in VLMs make OS agents a growing AI workload in interactive assistants and automated workflows~\cite{xie2024osworld,bonatti2024waa}.\looseness=-1

To complete a task, an OS agent runs a multi-step loop between a VLM (the \emph{policy}) served by an LLM inference engine and a desktop in an isolated sandbox.
In each step, the policy processes a sliding window of recent screenshots, generates hundreds to thousands of thinking tokens, and emits a concise structured action of a few dozen tokens, such as \texttt{click(x,y)}.
The desktop executes this parsed action and returns the next screenshot to the policy until completion.\looseness=-1

\begin{figure}[t]
  \centering
  \includegraphics[width=\columnwidth]{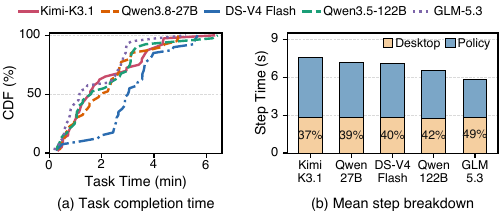}
  \caption{Task completion time and step breakdown on 40 OSWorld tasks~\cite{kimik31pro2026,qwen38_27b2026,dsv41flash2026,qwen35_122b2026,glm53flash2026}.
  (a)~Task time CDF across five open-weight VLMs.
  (b)~Mean step breakdown across the same five models.}
  \label{fig:intro-task-time}
\end{figure}

Unfortunately, OS agent tasks incur high end-to-end latency.
On 40 OSWorld tasks with five open-weight VLMs, completing a task takes 1.7--3.1\,min on average and up to 6.4\,min (Fig.~\ref{fig:intro-task-time}a), while each step takes 5.8--7.6\,s (Fig.~\ref{fig:intro-task-time}b).
Specifically, policy generation takes 3.0--4.8\,s, dominated by thinking tokens, while desktop execution remains nearly constant at 2.8\,s (37--49\%).
The two stages are executed sequentially at each step.\looseness=-1

Each GUI action triggers asynchronous updates and UI rendering whose effects do not appear immediately.
Runtimes~\cite{xie2024osworld,bonatti2024waa} therefore wait for a post-action settling interval, such as 2\,s in OSWorld.
This interval is necessary because desktop applications lack a uniform completion signal, and premature capture observes stale or partially rendered interfaces that reduce task success or require additional corrective steps~\cite{aggarwal2026cuaspeedrun,feng2023adat}.
Consequently, desktop execution time itself cannot simply be reduced.\looseness=-1

Inference optimizations~\cite{yu2022orca,sglang,huang2025guikv,eagle2024} accelerate only policy generation, leaving desktop execution latency unchanged.
Cross-task interleaving~\cite{abhyankar2024infercept,parrot2024,autellix2025}, on the other hand, schedules other tasks on the GPU during desktop execution.
While this improves overall throughput, each task still waits for its own desktop execution, leaving its task completion time unchanged or even longer under heavy batching.
The root cause of both limitations is that policy generation and desktop execution remain strictly sequential within each step.
Because the confirmed action is emitted only after thinking finishes, desktop execution cannot start before policy generation completes.\looseness=-1

In this paper, we argue that this strict sequential execution within each step is overly conservative.
Although thinking is essential for harder planning or recovery steps, we observe that the GUI action in many steps (e.g., clicking Save after typing a filename) is already determined by the current screenshot and history (\textbf{key insight}).
Our OSWorld study on Qwen3.8-27B shows that actions generated directly without thinking match those with full thinking on 60.1\% of steps and reduce median generation latency from 3.91\,s to 0.96\,s (\S\ref{sec:motivation-predictability}). Therefore, on these steps, desktop execution can start earlier without waiting for policy thinking, offering an opportunity to substantially reduce step latency. However, because the system cannot tell in advance whether a given step requires thinking, full policy generation must still run on every step to verify the action and preserve task accuracy.

\paragraph{Our approach: speculative action execution.}
Based on this insight, we propose \sys, an OS agent serving system that overlaps desktop execution with policy generation via \emph{speculative action execution}.
While the policy generates thinking tokens, a drafter emits a candidate action early, and the sandbox executes it on an isolated \emph{desktop branch} in parallel with remaining policy generation.
Forking the source desktop into a branch is necessary because unverified GUI actions modify desktop state in place and cannot be rolled back directly.
The candidate action is then verified once the policy finishes.
A matching branch (a \emph{hit}) is promoted in place and its screenshot is passed to the next step without waiting.
Otherwise, the mismatched branch (a \emph{miss}) is discarded and the confirmed action runs on the source desktop.
To achieve end-to-end speedup, the system must sustain fast, accurate drafting while incurring minimal runtime overhead, which poses two challenges.\looseness=-1

First, candidate actions must be drafted early and accurately without interfering with ongoing policy generation.
Prompting the unmodified policy only after the current screenshot arrives incurs a 0.96\,s startup latency, which shrinks the overlap window and limits speedup on steps with shorter policy thinking.
Meanwhile, achieving higher draft accuracy and stronger generalization requires training a dedicated drafter.
However, a separate draft model consumes substantial GPU memory for model weights, while standard LoRA alters prefix activations and doubles the prefix KV cache.
Running the drafter in parallel with policy generation also introduces severe scheduling, prefill, and kernel launch interference, increasing decoding latency and even causing end-to-end slowdown.\looseness=-1

Second, each isolated desktop branch must be created within tens of milliseconds to preserve the overlap window.
However, a live GUI desktop comprises dozens of processes, including the window server, desktop daemons, and applications.
These processes interact via shared memory, open files, and sandbox kernel state.
Whole-sandbox checkpoint/restore and VM or container cloning isolate this state, yet serialization and instance setup take hundreds of milliseconds to seconds.
In contrast, process-level \texttt{fork()} clones only a single process.
This primitive breaks inter-process GUI channels and shared memory, fails to isolate file writes or external side effects, and prevents clean in-place promotion.\looseness=-1

\paragraph{\spec.}
To address the first challenge, we design \spec based on the observation that drafting shares the policy's multimodal prompt prefix and only appends a short trigger suffix to generate tool arguments directly without thinking.
Rather than using a separate model or standard LoRA, \spec piggybacks a trained activated-LoRA (aLoRA) drafter onto the frozen policy and activates adapter weights only on that short suffix.
This design preserves prefix-KV sharing without duplicating memory.
To prevent drafting from stalling policy decoding, \spec skips redundant CPU copies for cached history screenshots, executes short suffix prefills with length-bucketed CUDA graphs, and attaches LoRA only to attention projections and \texttt{lm\_head}.
Once drafting finishes, \spec switches to an adapter-free CUDA graph so remaining policy generation incurs no adapter overhead.
To eliminate startup latency, we further propose a \emph{lookahead drafter} that generates candidate actions one step earlier, improving performance on steps with shorter policy thinking.\looseness=-1

\paragraph{\mirror.}
To address the second challenge, we design \mirror based on the observation that a GUI action modifies only user-space processes and their associated kernel resources, not the sandbox's guest kernel core.
Rather than cloning an entire sandbox, \mirror introduces a new OS primitive \texttt{dfork} that duplicates only desktop processes and their associated resources via copy-on-write within a single guest kernel.
We use pre-allocated address spaces and parallel scheduling to reduce fork latency from seconds to tens of milliseconds. It uses per-branch namespaces, shared memory, and file versions to isolate the effect of speculative action execution on desktop branches from the source desktop.\looseness=-1

We implement \sys on SGLang and gVisor~\cite{sglang,gvisor} and evaluate it across three dense and MoE policies on OSWorld.
\sys speeds up average step execution by up to 1.44$\times$ per domain and 1.23--1.28$\times$ overall without compromising task success.
Moreover, \mirror forks live desktops within 62\,ms, outperforming existing sandbox cloning by 8.8--48.2$\times$.
Meanwhile, \spec adds only 2.6\% latency overhead to policy generation.\looseness=-1

\section{Background and Motivation}
\label{sec:background}
\label{sec:motivation}

\subsection{OS Agents and Sequential Bottlenecks}
\label{sec:background-execution}
\label{sec:motivation-profile}
\label{sec:motivation-desktop}

\begin{figure*}[t]
  \centering
  \begin{minipage}[t]{\columnwidth}
    \centering
    \includegraphics[width=\columnwidth]{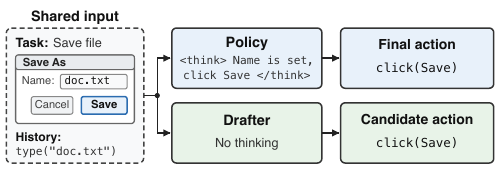}
    \caption{Policy generation and action drafting without thinking.
    Blue denotes the policy, and green denotes the drafter.}
    \label{fig:drafter-no-thinking}
  \end{minipage}\hfill
  \begin{minipage}[t]{\columnwidth}
    \centering
    \includegraphics[width=\columnwidth]{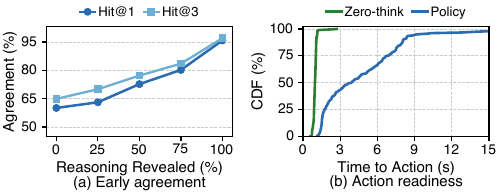}
    \caption{Action drafting without thinking on Qwen3.8-27B.
    (a)~Action agreement with full policy generation across revealed fractions of thinking tokens.
    (b)~CDF of time to a parsed action for action drafting ($r{=}0\%$) versus full policy generation.}
    \label{fig:sec32-predictability}
  \end{minipage}
\end{figure*}

GUI-driven OS agents~\cite{xie2024osworld,bonatti2024waa,zhou2024webarena,koh2024visualwebarena} execute a user task as a \emph{trajectory} of \emph{interaction steps} driven by a VLM (the \emph{policy}).
At each interaction step, the policy processes the task instruction, textual interaction history, and the $N$ most recent screenshots in the $N$-image sliding window. It then generates thinking tokens and emits a structured action (e.g., clicking coordinates, typing text, or pressing hotkeys).
Each trajectory interacts with an isolated source desktop whose multi-process GUI state persists across steps~\cite{xie2024osworld,gvisor}.
During desktop execution, the desktop executes the structured action, waits for UI rendering or page loading to settle, and captures the next screenshot, while multiple trajectories share GPU inference engines across separate CPU workers.

\paragraph{Exposed desktop execution.}
This sequential loop stalls every interaction step on desktop execution.
We profile Qwen3.8-27B and Qwen3.5-122B-A10B on SGLang~\cite{sglang} with prefix caching across one to eight H100 GPUs over 502 steps from 40 OSWorld tasks.
Unlike synchronous API calls that return once work completes, GUI input events such as mouse clicks and keystrokes return immediately upon injection. Application logic, window compositing, UI animations, and page loads continue asynchronously across multiple desktop processes.
Even transient pixel stillness does not guarantee readiness during network fetches or background writes, and premature capture returns stale or partially rendered interfaces that degrade task success or trigger extra corrective steps and longer task completion time~\cite{aggarwal2026cuaspeedrun,abhyankar2026osworldhuman,feng2023adat}.
OS agent runtimes~\cite{xie2024osworld,bonatti2024waa} therefore wait for a fixed post-action settling interval, such as 2\,s in OSWorld, before capturing and encoding the next screenshot, which leaves GPUs idle on that trajectory and makes desktop execution an unavoidable per-step cost.\looseness=-1

\paragraph{Limits of cross-task interleaving.}
Interleaving concurrent trajectories on the engine during exposed desktop execution raises aggregate throughput by 3.7$\times$ and 12.3$\times$ at 4 and 16 concurrent trajectories on Qwen3.8-27B with tensor parallelism ($\mathrm{TP}{=}2$).
However, interleaving never overlaps a trajectory's own desktop execution with its policy generation. Consequently, single-task completion time remains unimproved.
Instead, batching 16 concurrent multimodal requests slows per-request policy decoding from 79.0 to 47.1\,tokens/s and lengthens mean step latency from 8.4\,s to 10.9\,s.
Shortening task completion time therefore requires overlapping desktop execution with policy generation within the same interaction step.\looseness=-1

\subsection{Action Drafting without Thinking}
\label{sec:motivation-predictability}

Intuitively, overlapping desktop execution with policy generation appears infeasible because the policy emits its structured action only at the very end of the policy response (Fig.~\ref{fig:drafter-no-thinking}).
In our profile, thinking averages 274 tokens and reaches 556 at P90, whereas the structured action averages only 33.9 tokens.
More importantly, most thinking tokens review overall task progress, check constraints, or plan subsequent steps. In contrast, the immediate structured action (e.g., clicking a visible menu item, focusing an address bar, or confirming a dialog) is already constrained by the current screenshot and interaction history.\looseness=-1

To verify this property on Qwen3.8-27B~\cite{qwen38_27b2026}, we truncate the policy's thinking tokens after the first $r\%$ across the 333 states with non-empty thinking and close the thinking delimiter.
We then check whether the top-$K$ deduplicated candidate actions match the full-thinking greedy final action under our action matcher (\S\ref{sec:design-overview}).
As shown in Fig.~\ref{fig:sec32-predictability}(a), even at $r{=}0\%$ via action drafting without thinking, natural continuation already achieves 60.1\% hit@1 and 64.9\% hit@3. Even an immediate tool call without a summary sentence reaches 54.9\% hit@1 and 62.1\% hit@3.
As the revealed thinking prefix grows to 25\% and 50\%, hit@1 rises only gradually to 63.1\% and 72.7\%, because changes to the final action occur mostly near the end of thinking on harder steps involving multi-step planning or error recovery.\looseness=-1

\paragraph{Overlap window.}
Early agreement is useful only if a candidate action becomes ready early enough to run the 2.6--2.8\,s desktop execution before policy generation finishes.
We therefore measure the wall-clock time from request submission to a parsed action on the same held-out states on Qwen3.8-27B ($\mathrm{TP}{=}2$).
As shown in Fig.~\ref{fig:sec32-predictability}(b), action drafting without thinking produces a candidate action in 0.96\,s at the median and 1.08\,s at P90, whereas full policy generation takes 3.91\,s and 8.07\,s. This gap opens a 3.0--7.0\,s overlap window for desktop execution on most steps.\looseness=-1

\paragraph{Key insight.}
Desktop execution depends only on the concise structured action at the end of a policy response rather than the lengthy thinking tokens.
A candidate action can often be drafted from the current screenshot and interaction history seconds early, and verified once the policy emits its final action. Thus, an OS agent system can hide exposed desktop execution by overlapping it with policy generation.

\begin{figure*}[t]
  \centering
  \begin{minipage}[t]{\columnwidth}
    \centering
    \includegraphics[width=\columnwidth]{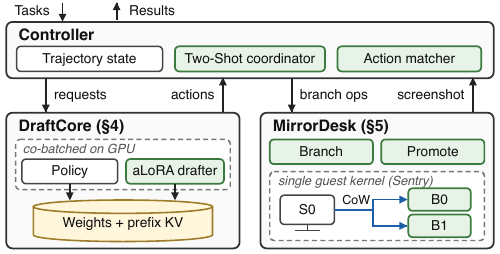}
    \caption{System overview of \sys.}
    \label{fig:eidolon-overview}
  \end{minipage}\hfill
  \begin{minipage}[t]{\columnwidth}
    \centering
    \includegraphics[width=\columnwidth]{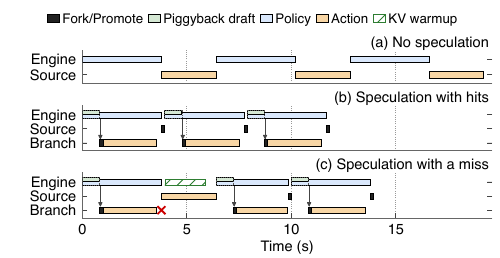}
    \caption{Step timelines of \sys across (a) sequential execution, (b) speculative hits, and (c) a speculative miss.}
    \label{fig:spec-action}
  \end{minipage}
\end{figure*}

\section{\sys Overview}
\label{sec:design-overview}

We design \sys, an OS agent serving system that hides exposed desktop execution behind the policy generation through speculative action execution.
As shown in Fig.~\ref{fig:eidolon-overview}, \sys consists of a centralized controller and two runtime components.
The controller manages active trajectories and desktop handles.
On the GPU serving side, \spec (\S\ref{sec:design}) colocates with the policy inside the inference engines to draft candidate actions via piggyback drafters and hide shifted-history re-prefill via proactive KV warmup during exposed desktop execution.
On the CPU worker side, \mirror (\S\ref{sec:design-fork}) runs inside gVisor's user-space guest kernel (the \emph{Sentry}~\cite{gvisor}) to execute candidate actions in isolated desktop branches and promote matched branches in place. It exposes four primitives: \texttt{dfork}, \texttt{execute}, \texttt{promote}, and \texttt{discard}.\looseness=-1

\paragraph{Hit workflow.}
The controller submits step $k$'s policy request to \spec and concurrently launches up to $K$ draft requests on the same engine, optionally including a lookahead draft request prepared before step $k$'s screenshot arrives.
While the policy is still generating its thinking tokens, a drafter emits a candidate action.
An isolated desktop branch is immediately created from the source desktop to execute that candidate action in \mirror (Fig.~\ref{fig:spec-action}b).
The emitted policy action is then verified against the candidates by the action matcher.
Following EAGLE~\cite{eagle2024}, it enforces lossless acceptance on parsed actions via exact matching under greedy decoding and speculative sampling under stochastic decoding, preserving the policy's distribution.
On a match, the controller instructs \mirror to promote the matched branch as the new source desktop, discards any sibling branches asynchronously, and immediately advances to step $k{+}1$ using the branch's captured screenshot (Fig.~\ref{fig:spec-action}b).\looseness=-1

\paragraph{Miss handling.}
On a miss, speculative branches are discarded and the policy's action is executed directly on the source desktop (Fig.~\ref{fig:spec-action}c).
If a mismatch or invalid candidate action is detected early, the controller cancels unfinished draft requests and halts branch execution.\looseness=-1

\section{\spec}
\label{sec:design}
Hiding desktop execution behind policy generation requires an accurate and fast VLM drafter, yet running such a drafter alongside the policy causes GPU memory contention and inference interference. We design \spec to resolve this challenge by piggybacking drafting on top of the policy.

\subsection{Piggyback Action Drafting}
\label{sec:design-speculator}

\begin{figure*}[t]
  \centering
  \includegraphics[width=\textwidth]{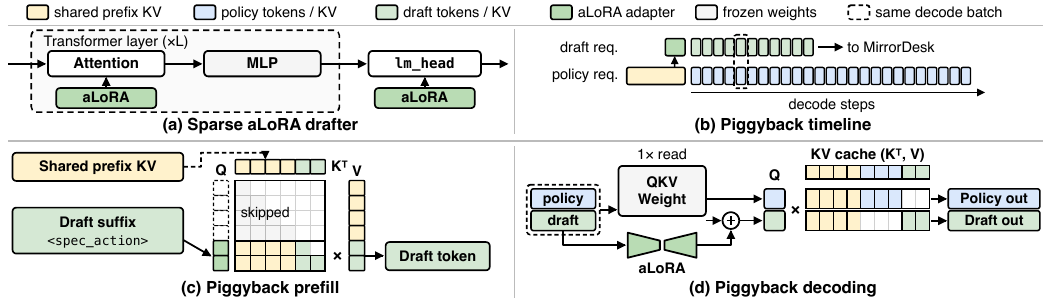}
  \caption{Piggyback action drafting in \spec.}
  \label{fig:spec-piggyback}
\end{figure*}

Action drafting without thinking (Fig.~\ref{fig:drafter-no-thinking}) involves a trade-off between accuracy and serving cost across existing drafter designs, as evaluated on Qwen3.8-27B over unseen OSWorld tasks and an offline repeated-task pool (Table~\ref{tab:drafter-strategies}).
Dedicated 8B or full-SFT 27B models improve repeated-pool accuracy to 60.3--76.0\%, but they duplicate model weights and cannot directly reuse the policy's prefix KV cache~\cite{liu2026droidspeak}.

\begin{table}[t]
  \centering
  \caption{Drafter alternatives on Qwen3.8-27B.
  W and KV denote weight and prefix-KV sharing ($^*$duplicates the vocabulary head).}
  \label{tab:drafter-strategies}
  \footnotesize
  \setlength{\tabcolsep}{1.5pt}
  \renewcommand{\arraystretch}{1.10}
  \begin{tabular*}{\columnwidth}{@{\extracolsep{\fill}}l|cc|rrr|rr@{}}
    \toprule
    & \multicolumn{2}{c|}{\textbf{Share}} & \multicolumn{3}{c|}{\textbf{Unseen (\%)}} & \multicolumn{2}{c}{\textbf{Repeated (\%)}} \\
    \cmidrule(lr){2-3}\cmidrule(lr){4-6}\cmidrule(l){7-8}
    \textbf{Drafter} & \textbf{W} & \textbf{KV} & \textbf{@1} & \textbf{@2} & \textbf{@3} & \textbf{@1} & \textbf{@3} \\
    \midrule
    Small model (8B) & \ding{55} & \ding{55} & 50.4 & 52.8 & 53.4 & 60.3 & 67.3 \\
    Full SFT (27B) & \ding{55} & \ding{55} & 59.7 & 63.3 & 63.9 & 76.0 & 81.0 \\
    MLP + Grid & \ding{51} & -- & 14.9 & 16.4 & 16.7 & 69.0 & 69.0 \\
    LM-head SFT & \ding{51} & \ding{51}$^{*}$ & 57.0 & 61.8 & 62.4 & 54.3 & 61.7 \\
    MTP-style head & \ding{51} & \ding{55} & 23.0 & 23.9 & 24.2 & 96.7 & 97.3 \\
    \rowcolor{gray!15}
    \textbf{\sys (aLoRA)} & \ding{51} & \ding{51} & \textbf{61.5} & \textbf{66.0} & \textbf{67.2} & \textbf{81.0} & \textbf{92.1} \\
    \bottomrule
  \end{tabular*}
\end{table}

Conversely, weight-sharing shallow heads such as MLP + Grid, LM-head SFT, and MTP-style head avoid separate models yet lose prefix KV compatibility or severely overfit training trajectories.
For instance, MTP-style head reaches 96.7\% on the training pool but drops to 23.0\% on unseen tasks.\looseness=-1

\paragraph{Activated-LoRA drafter.}
\spec uses an Activated LoRA (aLoRA)~\cite{greenewald2025alora} adapter on the frozen policy to achieve high drafting accuracy while sharing both model weights and prefix KV cache (Fig.~\ref{fig:spec-piggyback}a). This drafter reaches 61.5\% unseen and 81.0\% repeated-pool accuracy (Table~\ref{tab:drafter-strategies}).
Given the policy prompt, \spec forms a companion \emph{draft request} by appending \texttt{<spec\_action>} and the fixed tool-call \emph{skeleton} to emit action arguments directly.
Unlike standard LoRA~\cite{hu2022lora}, which modifies all tokens and invalidates the policy's prefix KV cache, aLoRA activates its adapter only from \texttt{<spec\_action>} onward, keeping all preceding KV states identical to the policy's for in-place sharing.\looseness=-1

\begin{figure*}[t]
  \centering
  \begin{minipage}[t]{\columnwidth}
    \centering
    \includegraphics[width=\columnwidth]{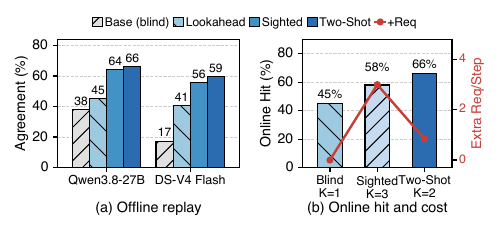}
    \caption{Accuracy and cost of Two-Shot Speculation.}
    \label{fig:sec53-twoshot}
  \end{minipage}\hfill
  \begin{minipage}[t]{\columnwidth}
    \centering
    \includegraphics[width=\columnwidth]{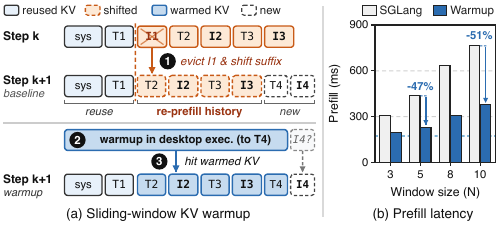}
    \caption{Proactive KV warmup mechanism and prefill latency impact.}
    \label{fig:prefill-sliding-images-kv}
  \end{minipage}
\end{figure*}

\paragraph{Piggyback prefill and decoding.}
Separate draft models and MTP heads maintain distinct layer weights and KV caches, and therefore require separate forward passes that stall policy decoding.
In contrast, shared frozen weights and prefix KV pages let \spec batch draft and policy requests inside the same forward pass across prefill and decoding (Fig.~\ref{fig:spec-piggyback}b).
During prefill (Fig.~\ref{fig:spec-piggyback}c), the scheduler defers each draft request until policy prefill populates the radix cache, then matches the shared prefix and branches the cache key at \texttt{<spec\_action>}. The draft request thus computes $Q$, $K$, and $V$ only on the short suffix while attending over both the shared prefix KV and its own suffix KV.
Active policy and draft requests execute together in one mixed decode batch during policy decoding (Fig.~\ref{fig:spec-piggyback}d).
The attention kernel remains unmodified because each request's page table maps the shared prefix pages alongside its private suffix pages in the unified KV pool. In adapted attention projections and \texttt{lm\_head}, a segmented LoRA kernel is appended after the base GEMM to accumulate adapter updates only on draft tokens.
Because LLM decoding is memory-bandwidth-bound on streaming frozen weights from HBM, this mixed decode batch reuses each HBM weight read across policy and draft tokens and uses otherwise idle GPU compute without stalling policy decoding.\looseness=-1

\paragraph{Drafter training.}
We train the aLoRA drafter offline across four stages.
After collecting non-speculative policy trajectories, we construct direct action targets from the same task instruction, screenshots, and interaction history by stripping the thinking tokens.
During training, the base weights remain frozen and cross-entropy loss is computed solely on the structured action tokens while masking out the prefix, \texttt{<spec\_action>}, and the tool-call skeleton. The resulting PEFT adapter is then loaded into the inference engine.\looseness=-1

\subsection{Making Piggyback Drafting Nearly Free}
\label{sec:design-low-overhead}

Piggyback action drafting shares frozen base weights and the prefix KV cache on the GPU. However, a naive implementation still delays policy generation due to substantial CPU scheduling and kernel-launch overheads.
\spec eliminates this interference across three stages.
First, at admission, \emph{lazy materialization} materializes pixel tensors only for the new current screenshot and skips cached images in the $N$-image window to cut CPU copy overhead on the scheduler thread.
Second, during prefill, eager execution of a short suffix dispatches hundreds of kernels from the CPU and stalls ongoing decoding~\cite{kamath2025podattention}.
We solve this problem by employing length-bucketed CUDA graphs for suffix prefill. At most one suffix prefill is admitted per batch so that concurrent drafts never fall back to multi-request eager execution.
Finally, to minimize decoding latency, rank-32 aLoRA is only attached to attention projections and \texttt{lm\_head}, skipping MLP layers (Fig.~\ref{fig:spec-piggyback}a). Once the draft request exits, decoding switches from the \texttt{lora} graph back to the \texttt{nolora} graph, eliminating adapter overhead on solo policy steps.\looseness=-1

\subsection{Two-Shot Lookahead Speculation}
\label{sec:design-prefill}
\label{sec:design-lookahead}

\begin{figure*}[t]
  \centering
  \begin{minipage}[t]{\columnwidth}
    \centering
    \includegraphics[width=\columnwidth]{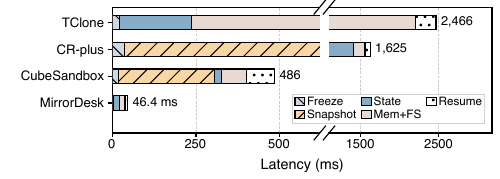}
    \caption{Desktop fork breakdown on LibreOffice Writer.}
    \label{fig:sec61-cloning}
  \end{minipage}\hfill
  \begin{minipage}[t]{\columnwidth}
    \centering
    \includegraphics[width=\columnwidth]{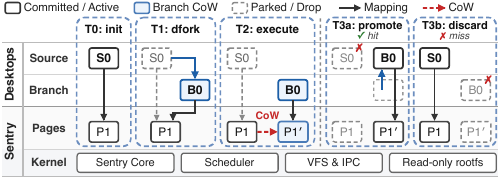}
    \caption{In-kernel desktop fork workflow in \mirror.}
    \label{fig:fork-overview}
  \end{minipage}
\end{figure*}
Even with near-zero overhead, the drafter still incurs a startup lag at the beginning of each step, which limits overlap on short policy generations.
Meanwhile, a larger sample budget of $K{>}1$ raises hit rate at the cost of extra drafting requests, which increase this lag and limit the overlap window.

\paragraph{Two-Shot Speculation.}
To eliminate startup lag and improve hit rate, we introduce a \emph{lookahead drafter} that drafts step $k$'s candidate action \emph{in advance} during step $k{-}1$'s exposed desktop execution before step $k$'s screenshot exists. We refer to the screenshot-grounded drafter as the \emph{sighted drafter}.
With a screenshot placeholder, the unmodified base model achieves only 38.0\% and 17.4\% offline agreement on Qwen3.8-27B and DeepSeek-V4 Flash, respectively. In contrast, a lightweight lookahead aLoRA adapter trained on placeholder prompts lifts agreement to 45.3\% and 40.8\% (Fig.~\ref{fig:sec53-twoshot}a).
\spec coordinates both drafters via \emph{Two-Shot Speculation}.
During step $k{-}1$'s desktop execution after policy generation finishes, the controller launches the lookahead drafter in advance to prepare a Shot~1 candidate action.
Once step $k$'s screenshot arrives at $t_k$, \mirror immediately forks the source desktop to execute Shot~1. Concurrently, \spec runs the sighted drafter alongside policy generation to emit a Shot~2 candidate action.
If Shot~2 differs from Shot~1, \mirror spawns a \emph{late sibling branch} to execute Shot~2 without delaying Shot~1.
Two-Shot Speculation raises the DeepSeek-V4 Flash hit rate from 45\% to 66\% and surpasses $K{=}3$ sighted-only sampling, while adding only minimal extra latency (Fig.~\ref{fig:sec53-twoshot}b).\looseness=-1

\paragraph{Proactive KV warmup.}
When exposed desktop execution occurs on a miss, the $N$-image sliding window evicts the oldest image, shifts retained token positions, and triggers \emph{shifted-history re-prefill} (\ding{182} in Fig.~\ref{fig:prefill-sliding-images-kv}a)~\cite{yao2025cacheblend}.
Once this window ($N{=}5$) slides, cache reuse drops from 78.9\% to 13.7\%, and sliding-step prefill scales 2.5$\times$ across $N{=}3$ to $10$ at $\mathrm{TP}{=}4$ (Fig.~\ref{fig:prefill-sliding-images-kv}b).
Yet once step $k$'s final action is emitted, step $k{+}1$'s shifted prompt up to response \texttt{T4} is already known except for screenshot \texttt{I4}.
\emph{Proactive KV warmup} is issued as a one-token request on the same replica while \mirror runs desktop execution (\ding{183}). Step $k{+}1$ then hits the warmed prefix KV cache (\ding{184}) and prefills only \texttt{I4}, cutting sliding-step prefill by 47--51\% at $N{=}5$ to $10$ (Fig.~\ref{fig:prefill-sliding-images-kv}b).
Under Two-Shot Speculation, Shot~1 already warms base KV states on standard Transformers. On hybrid recurrent-attention models, warmup runs first so that recurrent states are snapshotted for both Shot~1 and step $k{+}1$'s policy.
On a hit with a ready screenshot, the controller skips warmup and issues step $k{+}1$ directly.\looseness=-1

\section{\mirror}
\label{sec:design-fork}
Although \spec drafts candidate actions efficiently, fully overlapping the desktop execution still requires creating a desktop branch within tens of milliseconds, whereas existing sandbox cloning takes hundreds of milliseconds to seconds. To resolve this challenge, we design \mirror, which avoids cloning an entire desktop sandbox and instead forks only necessary process-owned state within the same kernel.\looseness=-1

\subsection{Limitations of Sandbox Cloning}
\label{sec:motivation-fork}

Fig.~\ref{fig:sec61-cloning} breaks down the per-step desktop fork latency of existing sandbox snapshot and cloning mechanisms on LibreOffice Writer on one shared 8-vCPU host.

\paragraph{Checkpoint/restore.}
Vanilla host CRIU~\cite{criu} fails on live GNOME desktops due to container \texttt{/proc} mounts, GTK \texttt{inotify} watches, and unlinked shared-memory segments. We therefore evaluate CR-plus, where gVisor's~\cite{gvisor} \texttt{runsc fork --strategy=checkpoint} is run over an in-memory \texttt{memfd} stream above the shared read-only \texttt{rootfs}.
Even without disk I/O, CR-plus takes 1,625\,ms on Writer because it spends 903\,ms to serialize the guest kernel's 887,000 objects and 471\,ms to reconstruct them (85\% of total latency).\looseness=-1

\paragraph{Copy-on-write cloning.}
Recent agent sandboxes apply copy-on-write (CoW) cloning across virtual machines or containers, yet a separate sandbox per step still exceeds this budget.
CubeSandbox~\cite{cubesandbox2026,dong2026deltabox} tracks dirty VM pages via soft-dirty bits and reflinks XFS volumes, yet per-step checkpoint and restore still take 486\,ms on Writer. This includes 286\,ms to save dirty pages, 75\,ms to clone storage and boot the VM, and 85\,ms to probe readiness.
Similarly, TClone~\cite{huang2026tclone} shares host memory pages across containers without disk writes, yet still requires 2,466\,ms on Writer. This includes 1,962\,ms for Btrfs snapshotting and socket cleanup across the 15\,GiB rootfs, 214\,ms for CRIU restore, and 268\,ms for startup.

\paragraph{Root cause.}
These systems snapshot or boot an entire VM or container at every step. However, one structured action and its 2.0\,s settling interval across OSWorld fault a median of only 201.7\,MiB of CoW pages (13.0\% of the 1.59\,GiB desktop). They touch 374 descriptors, mappings, tasks, and inodes (0.56\% of the guest kernel's object graph), and write 1.1\,KiB to storage ($<$0.01\%).
Thus, the guest kernel core, read-only mounts, and backing memory remain unchanged while an action mutates only state owned by 64--78 \emph{processes}.

\paragraph{Key insight.}
A desktop branch needs a private copy only of the resources its processes own, not of the guest kernel that serves them, and must preserve sharing among processes within a branch while isolating writes across branches.

\subsection{In-Kernel Desktop Fork (\texttt{dfork})}
\label{sec:fork-primitives}
Guided by this insight, \mirror forks a source desktop's processes and owned resources directly inside one guest kernel above the shared kernel core, read-only mounts, and backing memory file (Fig.~\ref{fig:fork-overview}).
Without snapshot serialization or new-sandbox reconstruction, \mirror cuts per-step desktop fork latency to 46.4\,ms on Writer (Fig.~\ref{fig:sec61-cloning}) and 45.8--62.0\,ms across OSWorld tasks (\S\ref{sec:eval-fork}), exposing \texttt{dfork}, \texttt{execute}, \texttt{promote}, and \texttt{discard} to the controller.\looseness=-1

\begin{figure*}[t]
  \centering
  \begin{minipage}[t]{\columnwidth}
    \centering
    \includegraphics[width=\columnwidth]{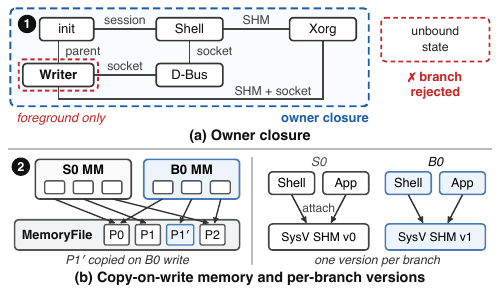}
    \caption{Duplicating process-owned state in \mirror.}
    \label{fig:fork-domain}
  \end{minipage}\hfill
  \begin{minipage}[t]{\columnwidth}
    \centering
    \includegraphics[width=\columnwidth]{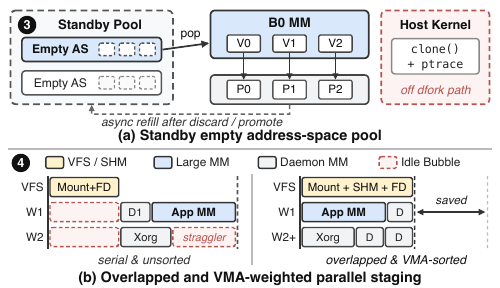}
    \caption{Fast branch materialization in \mirror.}
    \label{fig:fork-materialize}
  \end{minipage}
\end{figure*}

\paragraph{Owner closure.}
A desktop branch must cover every process reachable by a structured action, not just the foreground application.
\mirror starts from the source desktop's thread groups and expands the set across shared anonymous files, sockets, parent-child links, and sessions to form the \emph{owner closure} (\ding{182}, Fig.~\ref{fig:fork-domain}a). This closure spans the GNOME shell, X server, and D-Bus daemons.
Any branch request whose thread groups hold state without a runtime binding is rejected rather than copied partially.
During construction, the closure's thread groups are stopped, the kernel clock and network stack are paused, and the source desktop remains \emph{parked} while any branch runs. Input and screenshots thus never reach the wrong branch.
Across the closure, compact kernel metadata is duplicated directly, bulk private memory is deferred via copy-on-write, and shared memory and writable mounts are versioned once per branch.\looseness=-1

\paragraph{Memory and IPC state.}
POSIX \texttt{fork()} clones one process at a time, which breaks cross-process descriptors and drops \texttt{MADV\_DONTFORK} mappings.
All memory managers and file tables in the closure are instead duplicated together (\ding{183}, Fig.~\ref{fig:fork-domain}b).
Each branch memory manager marks private mappings copy-on-write over the shared memory file while preserving intra-process thread sharing and \texttt{MADV\_DONTFORK} regions. It also rebinds pipes, Unix sockets with queued data, \texttt{epoll} sets, timers, and pending signals to the branch's objects.
Because private page-table CoW does not isolate shared memory, each inherited System~V segment (e.g., 16--24\,MB X11 MIT-SHM framebuffers) is versioned once per branch via 64\,KB reference-counted chunks in the shared memory file. These chunks split lazily on write while preserving all process attachments within the branch (Fig.~\ref{fig:fork-domain}b, right).\looseness=-1

\paragraph{Filesystem views and versions.}
Per-branch host \texttt{mount} calls incur kernel lock contention under concurrency~\cite{chai2025afaas}.
Instead, each desktop mounts a read-only \texttt{rootfs} beneath an in-memory \texttt{overlay} upper layer and writable \texttt{tmpfs} mounts. It builds a private \emph{mount view} in the guest kernel to prevent branch path updates from touching host storage or the source desktop.
Writable \texttt{tmpfs} and \texttt{overlay} files are versioned over the same chunk-level CoW backing while preserving sparse holes, and open file descriptions, \texttt{mmap} regions, file locks, and \texttt{inotify} watches are rebound to branch versions.\looseness=-1

\paragraph{Fast branch materialization.}
Even within one guest kernel, instantiating 64--78 processes and over 22,000 VMAs on the critical path would stall \texttt{dfork} if host address-space setup and memory-tree duplication ran serially.
First, rather than invoking host \texttt{clone} and \texttt{ptrace} handshakes during \texttt{dfork}, a standby pool of pristine empty host address spaces is maintained in the background (\ding{184}, Fig.~\ref{fig:fork-materialize}a). Empty shells are popped in $O(1)$ to bind CoW page tables directly, and the pool is refilled asynchronously after \texttt{discard} or \texttt{promote}.
Second, address-space sizes are skewed between foreground applications with thousands of VMAs and small daemons. Memory-domain staging is therefore overlapped with filesystem and socket-graph construction, and address spaces are scheduled across worker threads in decreasing VMA and PMA order (\ding{185}, Fig.~\ref{fig:fork-materialize}b) to eliminate straggler bubbles.\looseness=-1

\subsection{Branch Isolation}
\label{sec:fork-isolation}

To isolate up to $K$ concurrent branches from the parked source desktop at low latency, \mirror combines per-branch guest namespaces~\cite{osman2002zap} with speculative state versioning~\cite{nightingale2005speculator,porter2009txos} inside one guest kernel while the outer gVisor sandbox enforces host containment.\looseness=-1

\paragraph{Kernel-table and network isolation.}
Each desktop branch receives private PID, mount, IPC, UTS, and network namespaces, preserving original PIDs while hiding tasks across sibling branches.
When Two-Shot Speculation spawns a late sibling branch while an earlier branch runs, \mirror briefly pauses the kernel, excludes active sibling namespaces from the source desktop's closure, and resumes all sibling branches concurrently.
To prevent cross-branch leakage through shared kernel tables, an independent shared-\texttt{futex} manager is allocated per branch so that wait queues on copy-on-write pages never cross-wake, alongside private \texttt{/proc} and \texttt{/sys} views filtered by the branch's namespaces.
Each branch also instantiates an independent loopback stack for local X11, D-Bus, and web traffic. Offline sandboxes fail closed on external egress, whereas networked sandboxes serialize external NIC access through an exclusive per-branch lease.\looseness=-1

\paragraph{Syscall guard.}
Each desktop branch runs under a \emph{syscall guard} that admits 179 modeled Linux syscalls on the fast path while screening multiplexed flags in \texttt{clone}, \texttt{unshare}, \texttt{prctl}, and \texttt{ioctl}.
Any unmodeled call is rejected before modifying unversioned state and blocks branch promotion.

\subsection{In-Place Promote and Discard}
\label{sec:fork-promote}

After policy verification completes, rejected branches are discarded or a matched branch is promoted in place without accumulating snapshot layers (T3a/b in Fig.~\ref{fig:fork-overview}).
On a miss, \texttt{discard} destroys the branch's tasks, reclaims its dirty pages and file versions in place, and immediately resumes the parked source desktop to execute the policy's confirmed action without a second branch.
On a match, \texttt{promote} verifies the branch's execution receipt and syscall guard before stopping sibling branches and retiring the old source desktop's thread groups.
Unlike overlay schemes that stack a new read-only layer at each checkpoint~\cite{dong2026deltabox,huang2026tclone}, in-place promotion reclaims the retired source desktop's versions directly in memory and keeps mount depth constant across long trajectories.\looseness=-1

\section{Evaluation}
\label{sec:eval}

\subsection{Experimental Setup}
\label{sec:eval-setup}

\paragraph{Testbed.}
We conduct online serving experiments on an 8-GPU Hopper server equipped with eight NVIDIA H100 80\,GB GPUs interconnected via NVSwitch, dual-socket Intel Xeon CPUs, and 2\,TB of DRAM.
Desktop environments are hosted on CPU worker nodes equipped with 96-thread Intel Xeon Gold 6442Y CPUs and 251\,GiB of DRAM.
\spec is built on SGLang~0.5.9~\cite{sglang} and PyTorch~2.9.1~\cite{paszke2019pytorch}, and \mirror runs inside our modified gVisor \texttt{runsc}~\cite{gvisor} hosting $1920\times 1080$ OSWorld Ubuntu~22.04 GNOME desktops.\looseness=-1

\paragraph{Models.}
To cover both dense and MoE VLM architectures across model families and TP configurations, we evaluate Qwen3.8-27B~\cite{qwen38_27b2026} ($\mathrm{TP}{=}4$), Qwen3.5-122B-A10B (Qwen3.5-122B)~\cite{qwen35_122b2026} ($\mathrm{TP}{=}4$), and DeepSeek-V4 Flash~\cite{dsv4vision2026} ($\mathrm{TP}{=}8$).
Each policy is paired with rank-32 aLoRA \emph{lookahead} and \emph{sighted} drafters trained on disjoint task trajectories under \emph{Two-Shot Speculation} with $K{=}2$.\looseness=-1

\paragraph{Workloads.}
Held-out OSWorld tasks are evaluated across all ten official OSWorld~\cite{xie2024osworld} domains.
Each trajectory retains the $N{=}5$ most recent screenshots for up to 30 interaction steps at temperature 0.2 with a 2.0\,s settling interval.

\begin{figure}[t]
  \centering
  \includegraphics[width=\columnwidth]{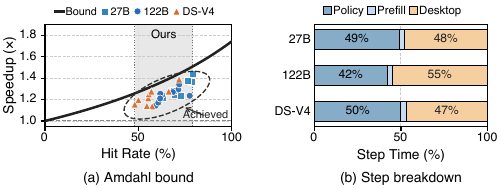}
  \caption{Theoretical speedup bound and sequential step breakdown ($N{=}5$ images).
  Dashed ellipse in (a) encloses all 27 pairs.\looseness=-1}
  \label{fig:e0-bound}
\end{figure}

\begin{figure*}[t]
  \centering
  \includegraphics[width=\textwidth]{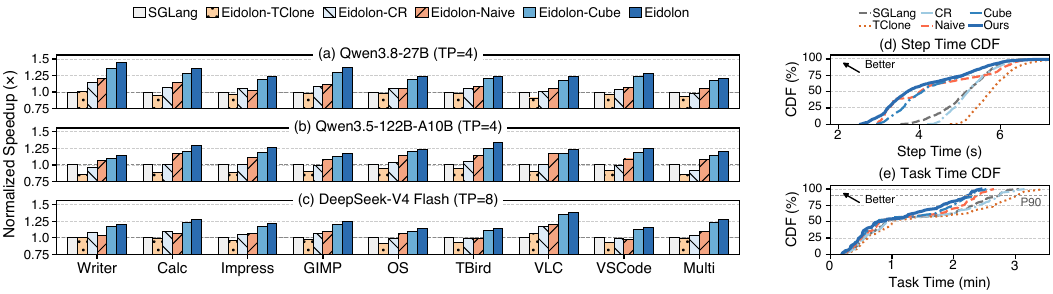}
  \caption{End-to-end step speedup normalized to SGLang across OSWorld (a)--(c) and latency CDFs on Qwen3.5-122B (d)--(e).}
  \label{fig:e1-opta}
\end{figure*}

\paragraph{Baselines.}
We compare \sys against five baselines: (1)~\emph{SGLang}~\cite{sglang} runs the standard sequential policy-then-desktop loop with continuous batching and asynchronous tool calling; (2)~\emph{\sys-TClone}~\cite{huang2026tclone} pairs \spec with TClone, which clones live desktops by combining CRIU process-tree restoration with CoW memory and storage sharing; (3)~\emph{\sys-CR}~\cite{gvisor,criu} represents sandbox checkpoint and restore, using CR-plus (\S\ref{sec:motivation-fork}) over in-memory \texttt{memfd} to eliminate disk I/O; (4)~\emph{\sys-Cube}~\cite{cubesandbox2026,dong2026deltabox} pairs \spec with CubeSandbox, which clones Firecracker microVMs; and (5)~\emph{\sys-Naive} pairs \mirror with stock SGLang multi-LoRA piggyback drafting without our low-overhead optimizations or KV warmup.\looseness=-1

\paragraph{Theoretical speedup analysis.}
Speculative step speedup follows Amdahl's law over the overlap-eligible time fraction $\alpha$ and the speculation hit rate $h$.
Sequential step latency across our 74 held-out OSWorld trajectories is split into 42--50\% policy generation, 3\% shifted-history re-prefill, and 47--55\% desktop execution (Fig.~\ref{fig:e0-bound}b).
Because overlapping step $i$ hides at most $\min(T_{\text{policy},i}, T_{\text{desktop},i})$, $\alpha = \sum_i \min(T_{\text{policy},i}, T_{\text{desktop},i}) / \sum_i T_{\text{seq},i}$ stays nearly identical at 42.6--42.9\% across all three policies and defines the unified zero-overhead bound $S^{\star}(h) = 1 / (1 - h\alpha)$ in Fig.~\ref{fig:e0-bound}(a).
Within \sys's hit-rate regime of 57.5--69.2\%, the upper bound ranges from 1.32$\times$ to 1.50$\times$.\looseness=-1

\subsection{Overall Performance}
\label{sec:eval-serving}
\label{sec:eval-e2e}

\paragraph{End-to-end speedup.}
We first evaluate end-to-end step speedup over SGLang across all 27 model--domain pairs on OSWorld (Figs.~\ref{fig:e1-opta}a--\ref{fig:e1-opta}c).
\sys achieves mean step speedups of 1.28$\times$, 1.24$\times$, and 1.23$\times$ on Qwen3.8-27B, Qwen3.5-122B, and DeepSeek-V4 Flash, respectively, and up to 1.44$\times$ on Writer.
These gains reach 89--93\% of the theoretical overlap bound $S^{\star}(h)$ (Fig.~\ref{fig:e0-bound}a) with no regression in any domain.
Structured workflows (e.g., Writer and Calc) benefit the most, as routine menu interactions yield high Two-Shot hit rates.
In contrast, speedups are more modest on exploratory OS and VS~Code tasks (1.14--1.28$\times$), where dynamic terminal and code contexts are harder to predict.
Overall, \sys speeds up every evaluated OSWorld domain across both dense and MoE policies.\looseness=-1

\paragraph{Comparison with baselines.}
\begin{figure*}[t]
  \centering
  \begin{minipage}[t]{\columnwidth}
    \centering
    \includegraphics[width=\columnwidth]{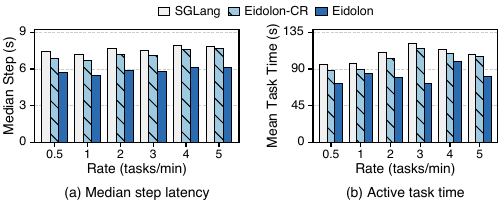}
    \caption{Multi-task serving across arrival rates on Qwen3.8-27B.}
    \label{fig:e3-online}
  \end{minipage}\hfill
  \begin{minipage}[t]{\columnwidth}
    \centering
    \includegraphics[width=\columnwidth]{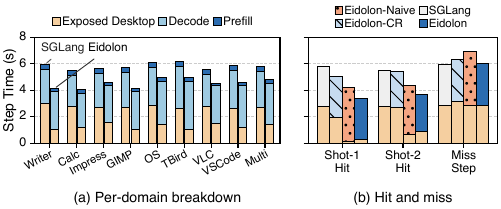}
    \caption{Per-step latency breakdown on Qwen3.8-27B.
    Left and right bars in (a) show SGLang and \sys.}
    \label{fig:e6-breakdown}
  \end{minipage}
\end{figure*}
\sys outperforms all four speculative baselines in Figs.~\ref{fig:e1-opta}(a)--\ref{fig:e1-opta}(c), even though all three sandbox baselines share the same \spec drafters.
Compared with \sys-TClone and \sys-CR, \sys achieves 1.26--1.39$\times$ and 1.17--1.26$\times$ faster steps on average, respectively.
\sys-TClone even performs worse than SGLang (0.89--0.97$\times$).
This slowdown occurs because Btrfs snapshotting and rootfs scans in TClone, as well as in-memory object restoration in CR-plus, take seconds and push desktop forking onto the critical path.
\sys is also 1.03--1.05$\times$ faster than \sys-Cube on average (up to 1.07$\times$ on Thunderbird and Calc).
Although microVM snapshots are faster than container checkpointing, promoted branches still incur 0.50--0.56\,s snapshot costs, whereas \mirror forks process state in place within one guest kernel.
Compared with \sys-Naive, \sys achieves 1.11--1.17$\times$ faster steps across the three policies (up to 1.22$\times$ on GIMP).
Even with \mirror's fast desktop fork, unoptimized LoRA co-batching and sliding-window re-prefill increase policy generation time and reduce the overlap benefit.
To realize speculative execution, a serving system therefore requires both low-overhead drafting and millisecond in-kernel desktop forking.\looseness=-1

\paragraph{Latency distributions.}
We next examine step-level and task-level latency distributions on Qwen3.5-122B (Figs.~\ref{fig:e1-opta}d--\ref{fig:e1-opta}e); the other two policies share a similar trend.
\sys reduces median step latency by 28.1\% (from 5.16\,s on SGLang to 3.71\,s) while keeping P95 tail latency slightly below SGLang (6.03 vs.\ 6.12\,s, Fig.~\ref{fig:e1-opta}d).
This gap between median and tail arises because matched speculations hide desktop execution on most steps, whereas the upper tail consists of miss steps where overhead remains near zero.
In contrast, \sys-CR and \sys-TClone offer no speedup at any percentile, and \sys-Cube lags \sys across matched steps.
Meanwhile, \sys-Naive incurs higher P95 tail latency than SGLang (6.36\,s) due to piggyback interference on misses.
These per-step savings reduce mean task completion time by 19.8\% and P90 completion time by 21.8\% (from 2.66\,min to 2.08\,min) across full trajectories (Fig.~\ref{fig:e1-opta}e).\looseness=-1

\paragraph{Concurrent arrival rates.}
We evaluate open-loop multi-task serving under Poisson arrivals from 0.5 to 5.0\,tasks/min on four $\mathrm{TP}{=}2$ Qwen3.8-27B replicas (Fig.~\ref{fig:e3-online}), hosting up to 12 concurrent trajectories at peak load.
Using four $\mathrm{TP}{=}2$ replicas instead of two $\mathrm{TP}{=}4$ replicas expands total KV capacity for concurrent tasks, at the cost of a smaller desktop step share (38\% vs.\ 48\%).
\sys maintains a 1.28--1.31$\times$ median step speedup over SGLang and outperforms \sys-CR by 1.19--1.26$\times$ across all arrival rates (Fig.~\ref{fig:e3-online}a).
As a result, mean and P90 task completion times drop by 12.5--39.9\% and 12.9--38.1\% relative to SGLang (Fig.~\ref{fig:e3-online}b).
These gains hold even under heavy load because multimodal KV capacity limits active decode concurrency per replica to 1--3 requests.
Consequently, piggyback drafting and CUDA-graph suffix replay avoid batching contention without an admission gate.\looseness=-1

\paragraph{Task success rate.}
\sys matches SGLang on OSWorld within sampling variance across all three policies (39.2\% vs.\ 38.8\% on 27B, 44.8\% vs.\ 44.6\% on 122B, 48.5\% vs.\ 48.3\% on DS-V4; mean steps within 0.2).\looseness=-1

\subsection{Performance Breakdown}
\label{sec:eval-breakdown}

\paragraph{Step breakdown.}
\begin{figure*}[t]
  \centering
  \begin{minipage}[t]{\columnwidth}
    \centering
    \includegraphics[width=\columnwidth]{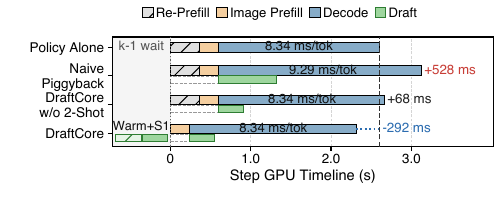}
    \caption{Step GPU execution timeline on Qwen3.8-27B.}
    \label{fig:e9-timeline}
  \end{minipage}\hfill
  \begin{minipage}[t]{\columnwidth}
    \centering
    \includegraphics[width=\columnwidth]{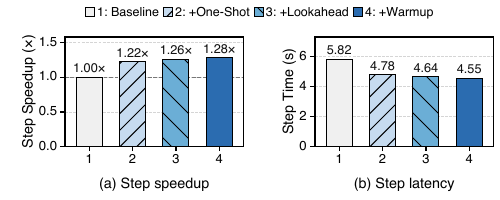}
    \caption{End-to-end factor ablation on Qwen3.8-27B.}
    \label{fig:e7-ablation}
  \end{minipage}
\end{figure*}
Mean step latency on Qwen3.8-27B is decomposed into exposed desktop execution, policy decoding, and policy prefill across all nine OSWorld domains (Fig.~\ref{fig:e6-breakdown}a).
\sys reduces exposed desktop execution by 43.0--64.3\% (54.0\% on average) across all domains, lowering its average share of step latency from 47.5\% under SGLang to 28.0\%.
Structured editing workflows see the largest desktop reduction because high Two-Shot hit rates allow most actions to finish before policy decoding completes (Table~\ref{tab:hit-rate}).
Meanwhile, two-row piggyback batching adds only 0.22--0.44\,s to policy decoding, while proactive KV warmup reduces policy prefill on sliding-window steps and critical-path promotion takes under 1\,ms.
Thus, hiding exposed desktop execution accounts for nearly all of the observed step speedup.\looseness=-1

\paragraph{Hit and miss steps.}
Fig.~\ref{fig:e6-breakdown}(b) divides Qwen3.8-27B steps into Shot-1 hits (49.6\%), Shot-2 hits (19.6\%), and miss steps (30.8\%).
\sys hides 82.4\% of desktop execution on hit steps, reducing mean exposed desktop time from 2.77\,s under SGLang to 0.48\,s.
Specifically, Shot-1 hits achieve a 1.72$\times$ step speedup over SGLang, whereas Shot-2 hits still reach 1.51$\times$.
Shot-1 hits avoid drafting delay by forking immediately at step start, while Shot-2 hits wait only for the brief sighted draft before forking.
\sys matches SGLang within 0.7\% on miss steps, because proactive KV warmup offsets \spec's piggyback overhead.\looseness=-1

In contrast, both \sys-Naive and \sys-CR suffer noticeable overhead on hits and misses in Fig.~\ref{fig:e6-breakdown}(b).
\sys-Naive increases step latency by up to 24\% over \sys on hit steps and by 16.8\% over SGLang on miss steps.
This slowdown stems from unoptimized LoRA co-batching and shifted-history re-prefill, which lengthen policy generation and mask the overlapped desktop execution.
Meanwhile, \sys-CR leaves 1.97\,s and 2.69\,s of exposed desktop execution on Shot-1 and Shot-2 hits, respectively, and raises latency on misses to 6.30\,s.
Its slow sandbox restoration prevents timely overlap on hits and can extend beyond short policy generations on late Shot-2 misses.\looseness=-1

\paragraph{Step GPU timeline.}
Fig.~\ref{fig:e9-timeline} traces GPU execution within one sliding-window step on Qwen3.8-27B ($\mathrm{TP}{=}4$) to explain how \sys avoids \sys-Naive's slowdown and matches SGLang on misses.
Without Two-Shot, Naive Piggyback delays policy generation by 528\,ms through screenshot copy stalls, eager suffix prefill, and full LoRA decoding.
In contrast, \spec w/o 2-Shot bounds sighted piggyback overhead to 68\,ms (3.4\% of solo policy decoding).
Under full \spec, 90\% of Shot~1 lookahead requests complete during step $k{-}1$'s desktop execution and add zero GPU cost to step $k$.
For hybrid models such as Qwen3.8-27B, a preceding warmup request snapshots recurrent state into the radix cache so that step $k$ skips the 360\,ms shifted-history re-prefill.
For standard Transformers, Shot~1's shared-prefix prefill warms base KV states directly.
\spec preserves this prefill saving and finishes GPU execution 292\,ms earlier than Policy Alone because Shot~2's overhead stays bounded at 68\,ms.\looseness=-1

\paragraph{End-to-end ablation.}
Fig.~\ref{fig:e7-ablation} breaks down the contribution of each \spec technique on Qwen3.8-27B ($\mathrm{TP}{=}4$) by enabling them incrementally over sequential serving with \mirror.
First, \texttt{+One-Shot Speculation} (\S\ref{sec:design-speculator}) achieves a 1.22$\times$ speedup (62.5\% hit rate) by piggybacking sighted drafting onto the policy engines without dedicated draft GPUs.
Under an equal 8-GPU budget, four $\mathrm{TP}{=}2$ \spec replicas finish a 24-task batch 29\% faster than a disaggregated setup dedicating two GPUs to draft models and six to policy replicas.
Second, \texttt{+Lookahead Speculation} (\S\ref{sec:design-lookahead}) increases the hit rate to 69.2\% and improves speedup to 1.26$\times$.
Launching Shot~1 before the new screenshot arrives removes drafting delay on most hit steps, while late sibling branches preserve Shot-2 coverage.
Finally, \texttt{+Warmup} (\S\ref{sec:design-prefill}) raises prefix KV reuse from 20.2\% to 69.5\% and brings full \sys to 1.28$\times$.
Each technique targets a distinct bottleneck, and together they realize the full end-to-end gain.\looseness=-1

\begin{table}[t]
  \centering
  \caption{Ablation of \mirror across five GUI applications.}
  \label{tab:mirror-ablation}
  \footnotesize
  \setlength{\tabcolsep}{4pt}
  \renewcommand{\arraystretch}{1.10}
  \begin{tabular*}{\columnwidth}{@{\extracolsep{\fill}}lrr@{}}
    \toprule
    \textbf{Techniques} & \textbf{Latency (ms)} & \textbf{Speedup} \\
    \midrule
    Disk C/R (whole sandbox) & 2,879.4 & 1.0$\times$ \\
    \midrule
    + In-memory \texttt{memfd} (CR-plus) & 2,896.5 & 1.0$\times$ \\
    + Cross-sandbox CoW clone & 515.2 & 5.6$\times$ \\
    + In-kernel desktop fork & 55.3 & 52.1$\times$ \\
    \rowcolor{gray!15}
    \textbf{+ Bounded GC (\mirror)} & \textbf{51.8} & \textbf{55.5$\times$} \\
    \bottomrule
  \end{tabular*}
\end{table}

\paragraph{\mirror breakdown.}
\label{sec:eval-branching}
\begin{figure*}[t]
  \centering
  \begin{minipage}[t]{\columnwidth}
    \centering
    \includegraphics[width=\columnwidth]{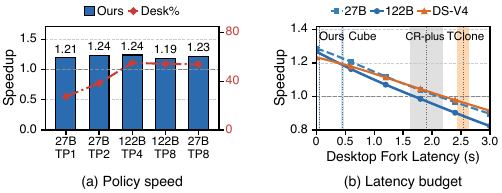}
    \caption{Sensitivity to policy speed and desktop fork latency.
    Shaded bands in (b) mark each sandbox's latency.}
    \label{fig:e8-sensitivity}
  \end{minipage}\hfill
  \begin{minipage}[t]{\columnwidth}
    \centering
    \includegraphics[width=\columnwidth]{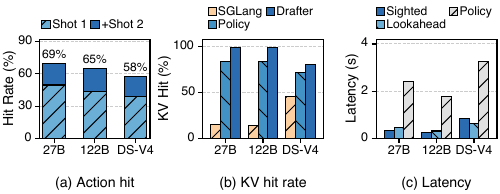}
    \caption{\spec microbenchmarks across policies.
    (b) evaluates sliding-window steps ($\ge 6$).}
    \label{fig:spec-micro}
  \end{minipage}
\end{figure*}
\begin{figure*}[t]
  \centering
  \begin{minipage}[t]{\columnwidth}
    \centering
    \includegraphics[width=\columnwidth]{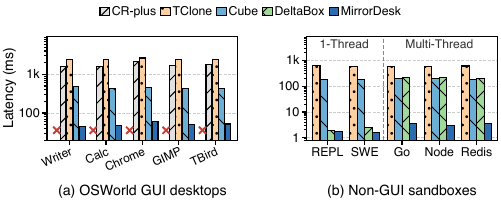}
    \caption{Desktop fork latency against external sandboxes.
    $\times$ in (a) marks DeltaBox failure on X11 GUIs.}
    \label{fig:mirror-competitors}
  \end{minipage}\hfill
  \begin{minipage}[t]{\columnwidth}
    \centering
    \includegraphics[width=\columnwidth]{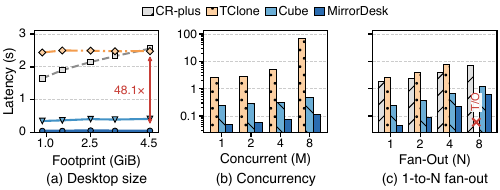}
    \caption{\mirror scalability across desktop sizes, concurrency, and $1\rightarrow N$ fan-out.
    T/O denotes timeout.}
    \label{fig:mirror-primitives}
  \end{minipage}
\end{figure*}
Table~\ref{tab:mirror-ablation} isolates each \mirror design choice over Disk C/R of the whole sandbox across five GUI applications on CPU worker nodes.
First, storing checkpoints in host \texttt{memfd} (CR-plus) yields no speedup, because desktop fork latency is dominated by guest-kernel object serialization and deserialization rather than disk I/O.
Second, cross-sandbox CoW cloning cuts mean fork latency by 5.6$\times$ to 515.2\,ms, yet booting a fresh guest kernel per branch still adds over 400\,ms.
Finally, in-kernel desktop forking duplicates only process-owned state inside one guest kernel, reducing latency by another 9.3$\times$ to 55.3\,ms.
Adding bounded GC prevents pause spikes over long trajectories and brings full \mirror to a 51.8\,ms mean, 55.5$\times$ faster than Disk C/R.\looseness=-1

\subsection{Sensitivity Analysis}
\label{sec:eval-sensitivity}

We evaluate \sys across different policy speeds and desktop fork latencies (Fig.~\ref{fig:e8-sensitivity}).

\paragraph{Different policy speeds.}
We evaluate \sys across different policy speeds by scaling tensor parallelism from $\mathrm{TP}{=}1$ to $\mathrm{TP}{=}8$ over five local Qwen deployments (Fig.~\ref{fig:e8-sensitivity}a).
\sys sustains 1.19--1.28$\times$ step speedups across all evaluated TP configurations without retuning its drafters, achieving the highest gains at intermediate TP settings.
This trend stems from two opposing bounds as policy latency decreases while desktop execution stays fixed.
At $\mathrm{TP}{=}1$, slow policy generation (7.31\,s) dominates step latency, limiting the desktop share to 27.4\% and capping speedup at 1.21$\times$.
In contrast, policy generation at $\mathrm{TP}{=}8$ finishes before desktop execution completes, raising the desktop share above 53\% and leaving residual desktop time exposed.\looseness=-1

\paragraph{Different desktop fork latencies.}
To quantify sensitivity to desktop fork speed, Fig.~\ref{fig:e8-sensitivity}(b) sweeps per-step fork latency up to 3\,s across the three policies.
Fork latency reduces step speedup only when it exceeds the slack between policy generation and desktop execution on hit steps.
Faster policies leave less slack and therefore lose all speedup earlier: Qwen3.5-122B falls below 1.0$\times$ once fork latency exceeds 1.7\,s, compared with 2.1\,s and 2.2\,s for DeepSeek-V4 Flash and Qwen3.8-27B, respectively.
Within \mirror's 46--62\,ms fork latency, all three policies retain 96--98\% of their gain at zero fork latency.
In contrast, slower sandboxes lose much of this benefit: CubeSandbox retains 70--82\%, CR-plus slows down Qwen3.5-122B to 0.97$\times$, and TClone reduces speedup below 1.0$\times$ across all three policies.\looseness=-1

\subsection{Microbenchmarks}
\label{sec:eval-fork}

\paragraph{Drafter hit rate.}
Fig.~\ref{fig:spec-micro}(a) breaks down \spec's online action hit rate across all 74 OSWorld evaluation tasks (with domain breakdowns in Table~\ref{tab:hit-rate}).
Two-Shot Speculation achieves overall hit rates of 69.2\%, 65.0\%, and 57.5\% on Qwen3.8-27B, Qwen3.5-122B, and DeepSeek-V4 Flash, respectively, remaining at least 48.0\% on every domain.
Lookahead drafting in Shot~1 covers 39.2--49.6\% of all steps with zero drafting delay, while sighted drafting in Shot~2 adds another 18.3--21.4\%.
Combining both shots handles routine multi-step sequences in advance while still adapting when newly rendered menus or dialogs change the screen.\looseness=-1

\begin{figure*}[t]
  \centering
  \begin{minipage}[t]{\columnwidth}
    \centering
    \includegraphics[width=\columnwidth]{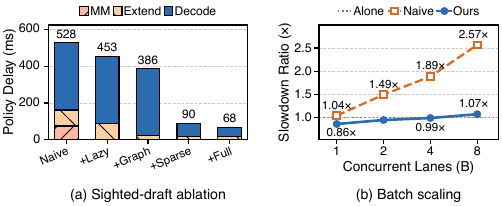}
    \caption{Piggyback drafting delay ablation and batch scaling.}
    \label{fig:e9-overhead}
  \end{minipage}\hfill
  \begin{minipage}[t]{\columnwidth}
    \centering
    \includegraphics[width=\columnwidth]{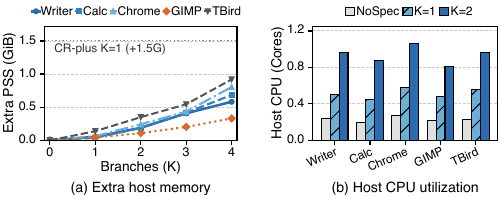}
    \caption{Memory and CPU overhead across five GUI applications.\looseness=-1}
    \label{fig:e9-sandbox-overhead}
  \end{minipage}
\end{figure*}

\paragraph{Prefix KV hit rate.}
Once the $N$-image sliding window ($N{=}5$) drops the oldest screenshot at Step~6, shifted token positions under SGLang reduce median policy prefix KV reuse to around 15\% on both Qwen models (Fig.~\ref{fig:spec-micro}b).
DeepSeek-V4 Flash retains 45.8\% reuse because its static system prefix is longer.
Proactive KV warmup and Shot~1 precompute the shifted history during desktop execution, restoring median policy KV reuse to 71.7--84.2\% across all three policies and cutting median prefill latency by 2.5--5.5$\times$.
Meanwhile, the scheduler defers Shot~2 until policy prefill populates the radix cache, reaching 80.1--99.4\% prefix KV reuse and prefilling only its short activation suffix.\looseness=-1

\paragraph{\spec latency.}
Fig.~\ref{fig:spec-micro}(c) compares median drafting latency against policy generation across all three models.
Sighted drafts complete in 0.32\,s on Qwen3.8-27B and 0.26\,s on Qwen3.5-122B (7.5$\times$ and 6.9$\times$ faster, respectively).
On DeepSeek-V4 Flash, sighted drafts take 0.84\,s (3.9$\times$ faster) and lookahead drafts take 0.64\,s inside the preceding desktop execution, leaving ample time to overlap.\looseness=-1

\paragraph{Sandbox comparison.}
Fig.~\ref{fig:mirror-competitors}(a) shows that \mirror forks live GUI desktops within 62\,ms, outperforming existing sandboxes by 8.8--48.2$\times$.
For non-GUI workloads (Fig.~\ref{fig:mirror-competitors}b), \mirror matches DeltaBox's warm \texttt{fork()} fast path under 2\,ms for single-threaded tasks, and outperforms DeltaBox, CubeSandbox, and TClone by up to 73.4$\times$, 114.1$\times$, and 357.7$\times$ on multi-threaded workloads.
These gains hold because \mirror avoids booting a VM or running CRIU while isolating multi-process state in one guest kernel.\looseness=-1

\paragraph{Scalability.}
Fig.~\ref{fig:mirror-primitives} evaluates \mirror's scalability across memory size, concurrent desktops, and $1\rightarrow N$ fan-out.
First, as workspace memory grows from 0.86\,GiB to 4.51\,GiB (Fig.~\ref{fig:mirror-primitives}a), \mirror's fork latency rises by only 5.2\,ms (to 53.2\,ms), outperforming competing sandboxes by 7.8--48.1$\times$ as whole-sandbox cloning scales with memory footprint.
Second, across $M{=}1$ to $8$ concurrent desktops (Fig.~\ref{fig:mirror-primitives}b), \mirror stays within 47.2--115.4\,ms and outperforms CubeSandbox by 4.1$\times$ at $M{=}8$.
In contrast, TClone degrades to 69.3\,s under Btrfs and container lock contention.
Finally, for $N{=}1$ to $8$ parallel branches (Fig.~\ref{fig:mirror-primitives}c), \mirror finishes $N{=}8$ in 0.59\,s (11.5$\times$ faster than CubeSandbox).\looseness=-1

\subsection{Overhead Analysis}
\label{sec:eval-draft}
\label{sec:eval-overhead}

\begin{table}[t]
  \centering
  \caption{Two-Shot speculation hit rate (\%) across domains.}
  \label{tab:hit-rate}
  {\fontsize{6.8}{8.6}\selectfont
  \setlength{\tabcolsep}{0.8pt}
  \renewcommand{\arraystretch}{1.10}
  \begin{tabular*}{\columnwidth}{@{\extracolsep{\fill}}lrrrrrrrrr|r@{}}
    \toprule
    \textbf{Policy} & \textbf{Writer} & \textbf{Calc} & \textbf{Impress} & \textbf{GIMP} & \textbf{OS} & \textbf{TBird} & \textbf{VLC} & \textbf{VSCode} & \textbf{Multi} & \textbf{All} \\
    \midrule
    27B   & 79.0 & 78.5 & 61.3 & 76.6 & 62.5 & 69.6 & 72.7 & 68.9 & 63.3 & \textbf{69.2} \\
    122B  & 59.2 & 71.3 & 68.4 & 60.6 & 62.7 & 71.8 & 77.5 & 61.7 & 61.6 & \textbf{65.0} \\
    DS-V4 & 50.0 & 66.2 & 55.2 & 55.6 & 57.4 & 54.5 & 71.7 & 48.0 & 57.0 & \textbf{57.5} \\
    \bottomrule
  \end{tabular*}}
\end{table}

\paragraph{\spec overhead.}
As shown in Fig.~\ref{fig:e9-overhead}(a), \spec adds only 68\,ms to the critical path (2.6\% of policy generation).
Among the optimizations, \texttt{+Lazy} and \texttt{+Graph} reduce delay from 528\,ms to 386\,ms through zero-copy cache checks and 18\,ms CUDA graphs.
\texttt{+Sparse} provides the largest reduction, lowering delay to 90\,ms by cutting batched kernel cost and capturing dual \texttt{lora}/\texttt{nolora} decode graphs.
Together, \texttt{+Full} reaches 68\,ms and stays low under concurrency (Fig.~\ref{fig:e9-overhead}b).
\spec keeps policy latency at 0.86--0.99$\times$ of Policy Alone for $B{=}1$ to $4$ as proactive KV warmup offsets drafting cost, and at only 1.07$\times$ at $B{=}8$.
In contrast, Naive reaches 2.57$\times$ under eager dispatch, whereas 99\% of \spec's suffix prefills remain on CUDA graphs.
Dual drafters and transient state use at most 0.35\,GiB (0.44\% of an 80\,GB GPU) via shared weights and per-step KV reclamation.\looseness=-1

\paragraph{Drafter training.}
Training each 29.1\,M-parameter rank-32 aLoRA drafter on Qwen3.8-27B takes 14.5 H100 hours over 9,004 steps.
Online, fusing detached drafter updates adds only 1.8\% per step.\looseness=-1

\paragraph{\mirror overhead.}
Fig.~\ref{fig:e9-sandbox-overhead} evaluates \mirror's host memory and CPU usage across five GUI applications.
Over the base desktop ($K{=}0$), \mirror incurs negligible metadata and adds only 38.4--141.5\,MiB PSS at $K{=}1$ (Fig.~\ref{fig:e9-sandbox-overhead}a).
Even at $K{=}4$, extra memory remains within 0.33--0.92\,GiB, below one CR-plus clone at $K{=}1$.
For host CPU usage (Fig.~\ref{fig:e9-sandbox-overhead}b), \mirror increases utilization from 0.25 to $\sim$0.53 cores at $K{=}1$ and $\sim$1.06 cores at $K{=}2$, under 1.1\% of a 96-thread worker.
Both overheads remain modest because the source desktop stays parked while sibling branches share one Sentry.\looseness=-1

\section{Related Work}
\label{sec:related}

\paragraph{Speculative action execution.}
Prior systems~\cite{specactions2025,xu2024conveyor,sui2026paste,yu2026pythia} speculate only on API or tool calls, while AOSpec~\cite{chen2026aospec} versions filesystem state and Crab~\cite{wu2026crab} runs CLI speculation atop container C/R.
\sys instead targets OS agent with desktops and speculates on GUI actions via aLoRA-based drafting.\looseness=-1

\paragraph{Speculative decoding.}
Token-level speculative decoding accelerates generation with draft models or heads~\cite{leviathan2023specdecode,chen2023specsampling,cai2024medusa,miao2024specinfer,eagle2024,gloeckle2024mtp,yan2025decoding} and adapts to agent batches and RL rollouts~\cite{wang2026agentspec,he2026rhymerl,hu2026tlt,nemosd2026}.
\spec instead skips thinking tokens via action drafting to emit candidate actions ahead of time atop multi-LoRA~\cite{chen2024punica,sheng2024slora} and aLoRA~\cite{greenewald2025alora}, orthogonal to token-level speculation.\looseness=-1

\paragraph{Sandbox cloning.}
Serverless and VM systems clone templates or snapshots to cut cold starts~\cite{lagarcavilla2009snowflock,cadden2020seuss,shillaker2020faasm,du2020catalyzer,ustiugov2021reap,wei2023mitosis,chai2025afaas}.
DeltaBox~\cite{dong2026deltabox} checkpoints offline CLI sessions with external proxies outside checkpoints, and TClone~\cite{huang2026tclone} clones GUI containers via CRIU while closing external sockets at fork time.\looseness=-1

\section{Conclusion}
\label{sec:conclusion}

We present \sys, which hides GUI desktop execution via piggyback drafting (\spec) and in-kernel desktop forking (\mirror), cutting exposed desktop execution by up to 64.3\% and speeding up OSWorld steps by up to 1.44$\times$.\looseness=-1

{\small \bibliographystyle{plain}
\bibliography{refs}}

\end{document}